\documentclass[twocolumn]{openjournal}
\usepackage{xcolor}
\usepackage{amsmath}
\usepackage{hyperref}
\hypersetup{colorlinks=true, linkcolor=linkcolor, citecolor=linkcolor, urlcolor=linkcolor}
\definecolor{linkcolor}{rgb}{0.0,0.3,0.5}
\newcommand{\mwd}{M_{\rm WD}}
\newcommand{\menv}{M_{\rm env}}
\newcommand{\al}{\alpha_{\rm CE}\lambda}
\newcommand{\msun}{\,M_\odot}
\newcommand{\rsun}{\,R_\odot}

\usepackage{tikz}
\usetikzlibrary{arrows.meta}
\usepackage{ragged2e}

\shorttitle{Dark companions of ELM white dwarfs}
\shortauthors{Adamane Pallathadka}

\begin{document}

\title{Dark Companions of Extremely Low-mass White Dwarfs Must Be Compact Objects}

\author{Gautham Adamane Pallathadka}
\affiliation{William H. Miller III Department of Physics \& Astronomy, Johns Hopkins University, 3400 N Charles St, Baltimore, MD 21218, USA}


\begin{abstract}
Extremely low-mass (ELM, $\lesssim0.3\msun$) white dwarfs (WDs) are the remnant He cores of red giants whose envelope is lost due to binary interactions. Such ELM WDs can harbor massive compact companions, which are used to infer the physics of binary interactions. Many ELM WD candidates are seen to be variable in photometric surveys, but the nature of the unseen companions that cause these variations remains unknown without further follow-up studies. Here, we use simple energy budget arguments of the $\alpha$-formalism of binary interactions to show that such dark companions, not seen in optical bands, must be compact objects -- either another WD or a neutron star. We find that the progenitor binaries of ELM WDs with brown dwarf or M dwarf companions do not have enough orbital energy to form detached binaries. We also compute the minimum mass of non-compact companions that can survive around low-mass WDs and show that this limit is robust against assumptions regarding the binary interaction physics. All known binaries of low-mass WD + low-mass companions agree with our results, within measurement uncertainties. Our result has major implications in the era of large-scale photometric surveys: discovery of an ELM WD with a dark companion immediately indicates a compact-object binary and, combining this result with the rarity of magnetic ELM WDs, any observed lightcurve variation in non-pulsating ELM WDs cannot arise from the reflection effect and suggests the presence of a massive companion.
\end{abstract}


\maketitle

\section{Introduction} \label{sec:intro}

\begin{figure*}[t!]
\centering
\begin{tikzpicture}[yscale=1.15,
  ms/.style={circle, draw=black, fill=orange!30, inner sep=0pt},
  wd/.style={circle, draw=black, fill=gray!60, inner sep=0pt, minimum size=4pt},
  elm/.style={circle, draw=black, fill=cyan!50, inner sep=0pt, minimum size=5.5pt},
  ns/.style={circle, fill=black, inner sep=0pt, minimum size=3.5pt},
  ce/.style={draw=gray, fill=gray!15, dashed},
  arr/.style={-{Stealth[length=5pt]}, thick},
  every label/.style={font=\scriptsize},
  label distance=2pt,
  aL/.style={font=\scriptsize, left=3pt},
  aR/.style={font=\scriptsize, right=3pt}]
\begin{scope}[xshift=0cm]
  \node[font=\small\bfseries] at (0,1.0) {(a)};
  \node[ms, minimum size=4.4mm, label=left:$0.8\msun$] at (-0.42,0) {};
  \node[ms, minimum size=11mm, label=right:$>8\msun$] at (0.75,0) {};
  \draw[arr] (0,-0.62) -- node[aL, align=left] {Common\\envelope} node[aR] {Supernova} (0,-1.22);
  \node[ms, minimum size=4.4mm, label=left:$0.8\msun$] at (-0.42,-1.7) {};
  \node[ns, label=right:Neutron star] at (0.262,-1.7) {};
  \draw[arr] (0,-2.08) -- node[aR, align=left] {Stable\\Roche lobe overflow} (0,-2.68);
  \node[elm, label=left:ELM WD] at (-0.297,-3.05) {};
  \node[ns, label=right:Neutron star] at (0.262,-3.05) {};
\end{scope}
\begin{scope}[xshift=4.8cm]
  \node[font=\small\bfseries] at (0,1.0) {(b)};
  \node[ms, minimum size=4.4mm, label=left:$0.8\msun$] at (-0.42,0) {};
  \node[ms, minimum size=7.5mm, label=right:$0.8$--$8\msun$] at (0.575,0) {};
  \draw[arr] (0,-0.62) -- (0,-1.22);
  \draw[ce] (0,-1.7) ellipse (0.85 and 0.42);
  \node[font=\scriptsize, left=4pt, align=left] at (-0.85,-1.7) {Common\\envelope};
  \node[ms, minimum size=4.4mm] at (-0.42,-1.7) {}; \node[wd] at (0.271,-1.7) {};
  \draw[arr] (0,-2.08) -- (0,-2.68);
  \node[ms, minimum size=4.4mm, label=left:$0.8\msun$] at (-0.42,-3.05) {};
  \node[wd, label=right:WD] at (0.271,-3.05) {};
  \draw[arr] (0,-3.4) -- node[pos=0.65, font=\scriptsize, anchor=south east, xshift=-2pt, align=left] {Common\\envelope} (-1.7,-4.45);
  \draw[arr] (0,-3.4) -- node[pos=0.65, font=\scriptsize, anchor=south west, xshift=2pt, align=left] {Stable\\Roche lobe overflow} (1.7,-4.45);
  \node[elm, label=left:ELM WD] at (-1.997,-4.6) {}; \node[wd, label=right:WD] at (-1.429,-4.6) {};
  \node[elm, label=left:ELM WD] at (1.403,-4.6) {};  \node[wd, label=right:WD] at (1.971,-4.6) {};
\end{scope}
\begin{scope}[xshift=9.6cm]
  \node[font=\small\bfseries] at (0,1.0) {(c)};
  \node[ms, minimum size=4.4mm, label=left:$0.8\msun$] at (-0.42,0) {};
  \node[ms, minimum size=4.0mm, label=right:$>0.6\msun$] at (0.40,0) {};
  \draw[arr] (0,-0.62) -- node[aR, align=left] {Stable\\Roche lobe overflow} (0,-1.22);
  \node[elm, label=left:ELM WD] at (-0.297,-1.7) {};
  \node[ms, minimum size=5.2mm] at (0.46,-1.7) {};
  \node[font=\scriptsize] at (0,-2.2) {(EL CVn-like)};
\end{scope}
\begin{scope}[xshift=14.0cm]
  \node[font=\small\bfseries] at (0,1.0) {(d)};
  \node[ms, minimum size=4.4mm, label=left:$0.8\msun$] at (-0.42,0) {};
  \node[ms, minimum size=3.0mm, label=right:$\lesssim0.6\msun$] at (0.35,0) {};
  \draw[arr] (0,-0.62) -- (0,-1.22);
  \draw[ce] (0,-1.7) ellipse (0.85 and 0.42);
  \node[font=\scriptsize, left=4pt, align=left] at (-0.85,-1.7) {Common\\envelope};
  \node[elm] at (-0.297,-1.7) {}; \node[ms, minimum size=3.0mm] at (0.35,-1.7) {};
  \draw[arr] (0,-2.08) -- (0,-2.68);
  \node[font=\Large, text=red!70!black, inner sep=0pt, label=right:merger] at (0,-3.05) {$\times$};
\end{scope}
\end{tikzpicture}
\caption{Illustration showing the formation channels of ELM WDs. We show a $0.8 \msun$ primary main-sequence star in binaries with main-sequence stars of various masses. Channels (a,b,c) lead to observed binaries of ELM WDs, while in this work we rule out the channel (d) and show that binaries of ELM WDs with M dwarfs and brown dwarfs cannot form. }
\label{fig:channels}
\vspace{5mm}
\end{figure*}
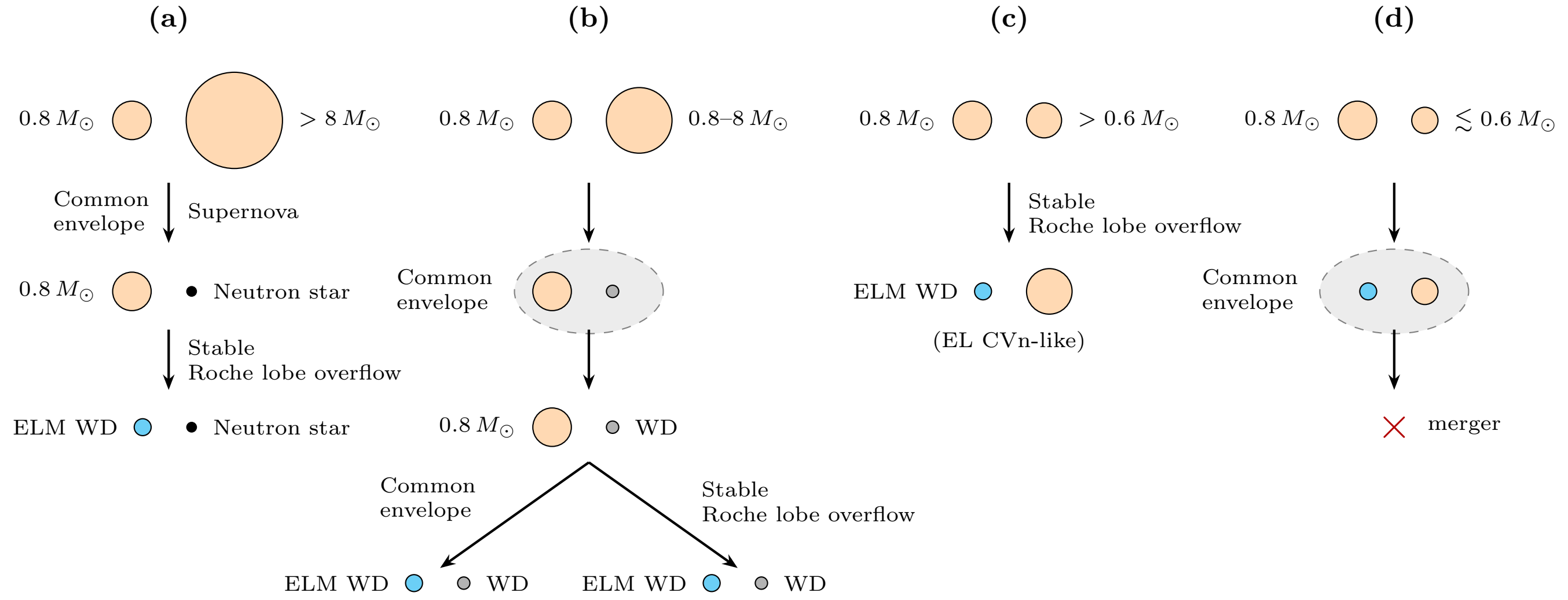

White dwarfs (WDs) are remnant cores of stars in the mass range of 0.8--$8\msun$ and have a mass distribution that peaks near $0.6\msun$. In the past decade or so, a large number of low-mass WDs with masses below $0.45\msun$ have been discovered \citep{brown_elm_2020}, which cannot form on their own since the main-sequence lifetime of the corresponding progenitors would be greater than the age of the universe. Such systems are formed when a post-main-sequence star loses its envelope due to binary interactions, leaving behind the core mostly composed of He. At the lowest mass end lie the extremely low-mass (ELM) WDs, with masses $\lesssim0.3\msun$, which are remnant He cores of stars on the red giant branch \citep{marsh_low-mass_1995,brown_elm_2010}. The envelope loss of the giant can go through two pathways, both starting with the giant filling its Roche lobe as it evolves and transferring mass onto the companion \citep{eggleton_approximations_1983}. If the mass transfer is stable then the companion can accrete the transferred mass \citep{rappaport_relation_1995,lin_lmxb_2011,istrate_models_2016,li_formation_2019}, but if the mass transfer is unstable then it leads to the common envelope (CE) phase. During the CE phase the envelope engulfs the entire binary and is eventually ejected due to the transfer of energy from the orbit to the envelope, leaving behind a binary \citep{eggleton_common_1976,webbink_double_1984,ivanova_common_2013,li_formation_2019}. In Fig.~\ref{fig:channels} we show an illustrative picture of the various channels that involve such mass transfer and lead to the formation of ELM WDs.

The known companions of ELM WDs include WDs, neutron stars, and massive main-sequence stars. \citet{brown_elm_2020} discover 98 ELM WD binaries through spectroscopic radial velocity variability. These measurements only provide minimum mass for the invisible binary companions, but \citet{brown_elm_2020} find that all the companions are consistent with being a WD, although their selection function excluded red-excess objects to avoid quasars and thus implicitly biased against non-compact companions. There are also a number of known ELM WD + visible main-sequence binaries \citep{gao_white_2023}, and, at slightly higher WD masses ($<0.45 \msun$), there are also a number of known M dwarf and brown dwarf companions \citep{brown_photometric_2023,zorotovic_close_2022}. Cooled low-mass WDs have radii of $\lesssim 0.02\rsun$ and thus non-compact companions can be identified with excess flux in near infrared bands. However, young proto-ELM WDs, less than about a Gyr after the loss of the envelope, are inflated with radii as high as $\sim 0.5\rsun$ \citep{althaus_new_2013,istrate_models_2016}, and have been detected in Zwicky Transient Facility (ZTF) data \citep{el-badry_birth_2021,adamane_pallathadka_discovery_2024}. While main-sequence companions with radius $\gtrsim 0.5 \rsun$ can still show up as red excess, proto-ELM WDs can outshine more compact companions and the nature of the secondary star can only be determined with extensive follow-up and, in face-on systems, even that may not be sufficient. Throughout this work, we call companions with radius $< 0.5 \rsun$ as the dark companions, which includes brown dwarfs, M dwarfs, WDs, and neutron stars.

Many ELM WDs, particularly those that are still inflated and not yet fully degenerate, show lightcurve variations. WDs along the instability strip show lightcurve variations due to pulsations, but outside of it the nature of these variations cannot be determined without detailed follow-up \citep{burdge_systematic_2020,el-badry_birth_2021}. In a short-period binary, a low-mass WD can get tidally distorted due to the companion, leading to ellipsoidal variations \citep{hermes_radius_2014}, and high mass-ratio binaries can also show Doppler beaming signal \citep{shporer_ground-based_2010,adamane_pallathadka_presaging_2026}. A non-compact companion irradiated by the primary can produce reflection effect that mimics these signals from high mass-ratio binaries, especially in low signal-to-noise ratio lightcurves. This is particularly troublesome in the era of the Vera C.\ Rubin Observatory's Legacy Survey of Space and Time (LSST; \citealt{ivezic_lsst_2019}), which will measure periodic variability for a large number of faint ELM WDs. This work is motivated by the need to identify the most interesting double white dwarf binaries with high mass ratio for high-resolution follow-up spectroscopic studies. 

\citet{rebassa-mansergas_post-common_2011} found a dearth of ELM WDs in post-CE WD + main-sequence binaries and suggested that such binaries merge during the CE.
\citet{chen_formation_2017} showed that observed EL CVn binaries, which are eclipsing binaries of ELM WDs with A- or F-type stars, cannot be formed via a CE phase but rather form as a result of stable mass transfer. \citet{nelemans_formation_1998} discuss destruction of planetary companions during the CE phase and find that planetary companions below $0.02\msun$ cannot survive around a $0.33\msun$ WD. Along the same lines, \citet{zhang_formation_2026} showed that the survival of a $0.06\msun$ brown dwarf in a binary with an ELM WD requires the WD mass to be greater than $0.28\msun$. Thus, it is clear that there is a connection between the formation mechanism and the kind of companions that a low-mass WD can host. However, a general quantitative limit on the companion masses of low-mass WDs is still missing.

In this work, we generalize the above arguments to show that all dark companions of ELM WDs must be compact objects and progenitor binaries with low-mass main-sequence companions cannot produce detached binaries because the orbit does not have enough energy to unbind the envelope without the companion overflowing its Roche lobe. In Section~\ref{sec:derivation} we derive a numerically solvable expression for the lower limit on the mass of the companion as a function of WD mass and provide quantitative limits on the minimum mass of a non-compact dark companion for different low-mass WDs. In Section~\ref{sec:discussion} we discuss the robustness of our result to varying assumptions, compare our result with known systems, and discuss the implications of our results for future surveys. Throughout, we use masses in $M_\odot$, radii and separations in $R_\odot$, luminosities in $L_\odot$, and write mass ratios as donor ($M_1$) over accretor ($M_2$).

\section{Lower limit on the companion mass} \label{sec:derivation}

\subsection{Initial binary setup} \label{sec:init}
The progenitor of the ELM WD is a red giant branch star with mass $M_1$, and its He core mass at the onset of mass transfer is $\mwd$. We consider primaries with masses greater than $0.8\msun$, which is near the limit where main-sequence lifetime is less than the Hubble time at low metallicities \citep{dotter_mesa_2016,choi_mesa_2016,dotter_mesa_2026,bauer_mesa_2026}. The companion (mass $M_2$, radius $R_2$) is an initially less massive star than the progenitor. A giant's radius is set by its core mass (for $M_1<2\msun$), and we use the fit of \citet{nelemans_first_2025} to obtain the giant's radius at the onset of mass transfer for two different metallicities
\begin{equation}
\begin{split}
R_1&=R_0\,\mwd^6/(1+45\mwd^5),\\
R_0&=
\begin{cases}
    3\times10^4, & Z=0.02,\\
    2.4\times10^4, & Z=0.0045.
\end{cases}
\end{split} \label{eq:rc}
\end{equation}
We adopt $Z=0.02$ throughout and use $Z=0.0045$ to test the robustness of our result (Section~\ref{sec:robust}).
At the onset of mass transfer, the giant fills its Roche lobe and the radius is given by \citep{eggleton_approximations_1983},
\begin{equation}
R_1 = r_L(q_i)\,a_i,\qquad q_i=\frac{M_1}{M_2}, \label{eq:onset}
\end{equation}
with 
\begin{equation}
r_L(q)=\frac{0.49\,q^{2/3}}{0.6\,q^{2/3}+\ln(1+q^{1/3})}. \label{eq:egg}
\end{equation}
Thus, for a given $(\mwd,M_1,M_2)$, the separation $a_i$ and period at onset of mass transfer are fixed.

Once the mass transfer begins, whether it results in a CE (dynamically unstable) or a stable Roche-lobe overflow (dynamically stable) is set by the critical mass ratio, $q_{\rm crit}$, and the response of both the donor and the accretor to the mass transfer. For companions with masses below $M_{2,\max}=M_1/q_{\rm crit}$, the mass transfer from the donor results in a CE engulfing the entire binary. Table~\ref{tab:qcrit} lists the published values of $q_{\rm crit}$ for giants for different core masses. The fit of \citet{hurley_evolution_2002} gives $M_{2,\max}>M_1$, so every companion lighter than the donor is forced into a CE. The models of \citet{temmink_coping_2023} give $q_{\rm crit}=1.4$ for ELM WDs and, thus, every M dwarf companion leads to a CE. The models of \citet{ge_adiabatic_2020} also give similar values, $q_{\rm crit}=0.9$--1.4, which force every companion of ELM WD below $\sim0.6\msun$ into a CE. For higher initial masses, the mass transfer will lead to a CE for higher companion masses due to higher $M_{2,\max}$ and relatively similar $q_{\rm crit}$ \citep{ge_adiabatic_2020}. \citet{pavlovskii_mass_2015} find significantly higher $q_{\rm crit}$, so that a more massive M dwarf could in principle keep the transfer stable \citep{zhao_radius_2024}. However, the source of this difference in $q_{\rm crit}$ is unclear \citep{ge_adiabatic_2020,temmink_coping_2023}. Regardless, in the case of stable mass transfer, the giant transfers $\geq0.4\msun$ of mass, and the now more massive star ($M_2$) would no longer remain dark and would be visible in the red end of the optical bands. This is similar to the formation mechanism for EL CVn binaries, as discussed by \citet{chen_formation_2017}. 

We see that $q_{\rm crit}$ may rise at higher WD masses and lead to stable mass transfer for M dwarfs above $0.25\msun$, resulting in visible companions. However, for higher initial masses $M_1$, these binaries will lead to a CE phase since $M_{2,\rm{max}}$ rises. Hence, we consider that all binaries with dark M dwarf or brown dwarf companions must have undergone a CE phase.

\begin{table}[t!]
\centering
\caption{\justifying Critical mass ratios, $q_{\rm crit}=(M_1/M_2)_{\rm crit}$, for giants with He cores of mass $M_{\rm WD}$. $M_{1}$ is the range of donor masses behind each $q_{\rm crit}$.\label{tab:qcrit}}
\footnotesize
\setlength{\tabcolsep}{2.5pt}
\begin{tabular}{lcccc}
\hline\hline
Source & $M_{1}$ & \multicolumn{3}{c}{$q_{\rm crit}$ at $M_{\rm WD}=$} \\
 & ($M_\odot$) & $0.2\msun$ & $0.3\msun$ & $0.4\msun$ \\
\hline
\citet{hurley_evolution_2002} & 0.8 & 0.64 & 0.65 & 0.67 \\
\citet{temmink_coping_2023} & 1.0 & 1.4 & 1.4 & 3 \\
\citet{ge_adiabatic_2020} & 0.8 & 0.9 & 1.4 & 3.5 \\
\citet{pavlovskii_mass_2015} & 1--10 & \multicolumn{3}{c}{1.5--2.2} \\
\hline
\end{tabular}
\vspace{5mm}
\end{table}

\subsection{Common envelope phase} \label{sec:ce}

We describe the CE with the standard $\alpha$-formalism, with efficiency $\alpha_{\rm CE}$ and envelope structure parameter $\lambda$ \citep{webbink_double_1984,de_kool_common_1990}. In the $\alpha$-formalism, we assume that once the binary enters the CE phase, a fraction $\alpha_{\rm CE}$ of the released orbital energy goes into the envelope and unbinds it, leaving a detached binary. The envelope, $\menv=M_1-\mwd$, is bound to the core with binding energy given by
\begin{equation}
E_{\rm bind} = -\frac{G M_1 \menv}{\lambda R_1}, \label{eq:ebind}
\end{equation}
and the orbital energies before and after the CE are
\begin{equation}
E_{{\rm orb},i}=-\frac{GM_1M_2}{2a_i},\qquad E_{{\rm orb},f}=-\frac{G\mwd M_2}{2a_f}. \label{eq:eorb}
\end{equation}
Envelope ejection requires $E_{\rm bind}=\alpha_{\rm CE}(E_{{\rm orb},f}-E_{{\rm orb},i})$. Using the Roche-lobe overflow condition, $R_1/a_i=r_L(q_i)$, the final separation is
\begin{equation}
a_f=\frac{\al\,\mwd M_2 R_1}{M_1\left[2\menv+\al M_2\,r_L(q_i)\right]}. \label{eq:af}
\end{equation}

For the companion to survive the CE phase its radius must remain smaller than its Roche-lobe radius to avoid destructive mass transfer \citep{nelemans_formation_1998,schreiber_three_2015,zhang_formation_2026},
\begin{equation}
R_2 \le r_L(M_2/\mwd)\,a_f. \label{eq:surv}
\end{equation}
For M dwarfs we use the mass-radius relationship by \citet{schweitzer_carmenes_2019}, 
\begin{equation}
R_2=0.0282+0.935\,M_2. \label{eq:rms}
\end{equation}
For brown dwarfs ($M_2<0.075\msun$) we use the mass-radius relationship by \citet{burrows_theory_2001} at an age of 10\,Gyr, 
\begin{equation}
R_2=0.081\left(\frac{M_2}{0.05}\right)^{-0.145}\left(\frac{t}{10\,{\rm Gyr}}\right)^{-0.051}. \label{eq:rbd}
\end{equation}
Combining Eqs.~\ref{eq:af} and \ref{eq:surv},
\begin{equation}
\begin{split}
&\al\,\mwd M_2 R_1\,r_L(M_2/\mwd)\\
&\qquad\ge M_1R_2\left[2\menv+\al M_2\,r_L(q_i)\right],
\end{split} \label{eq:full}
\end{equation}
or, solved for the efficiency,
\begin{equation}
(\al)_{\rm crit}=\frac{2M_1\menv R_2/M_2}{\mwd R_1 r_{L,2}-M_1R_2\,r_{L,1}}, \label{eq:alcrit}
\end{equation}
with $r_{L,1}=r_L(q_i)$ and $r_{L,2}=r_L(M_2/\mwd)$. This gives us a numerically solvable equation for the minimum companion mass that survives the CE phase.

Several independent observations have shown that $\alpha_{\rm CE}\sim0.3$ can reconstruct the post-CE binaries \citep{zorotovic_post-common-envelope_2010,zorotovic_close_2022,scherbak_white_2022}, and we adopt $\alpha_{\rm CE}=0.3$. Rather than fixing $\lambda$, which can be approximated by 0.5 \citep{de_kool_common_1990,zorotovic_post-common-envelope_2010}, we compute it with the fit of \citet{claeys_theoretical_2014} to detailed models of giants. For a giant with a convective envelope,
\begin{equation}
\begin{split}
\lambda&=
\begin{cases}
    2\big(\lambda_2+\menv^{1/2}\left(\lambda_1-\lambda_2\right)\big),\quad& \menv<1\\
    2\lambda_1,\quad& \menv\geq1
\end{cases}
\end{split} 
\label{eq:lam}
\end{equation}
with
\begin{equation}
\begin{split}
\lambda_1&=\min\left(0.80,\ \frac{3}{2.4+M_1^{-3/2}}-0.15\log_{10}L_1\right),\\
\lambda_2&=0.42\left(\frac{R_{\rm ZAMS}}{R_1}\right)^{0.4},
\end{split} \label{eq:lam12}
\end{equation}
where $R_{\rm ZAMS}$ is the zero-age main-sequence radius of the progenitor from \citet{tout_zero-age_1996}, whose coefficients depend on $Z$, and $L_1$ is the luminosity of the giant. Like the radius, the luminosity of a red giant branch star is set by its core mass, and we use the core mass--luminosity relation of \citet{hurley_comprehensive_2000}, 
\begin{equation}
L_1=\min\left(B\mwd^3,\,D\mwd^6\right), \label{eq:lgb}
\end{equation}
with $B=\max\left(3\times10^4,500+1.75\times10^4M_1^{0.6}\right)$ and $\log_{10}D=5.37+0.135\log_{10}(Z/0.02)$. For the giants relevant here ($M_1=0.8$--$1.2\msun$, $\mwd=0.15$--$0.40\msun$), $\lambda=0.5$--1.6, larger for more massive progenitors and smaller cores.

\subsection{Result} \label{sec:result}
\begin{figure}[t!]
\centering
\includegraphics[width=\columnwidth]{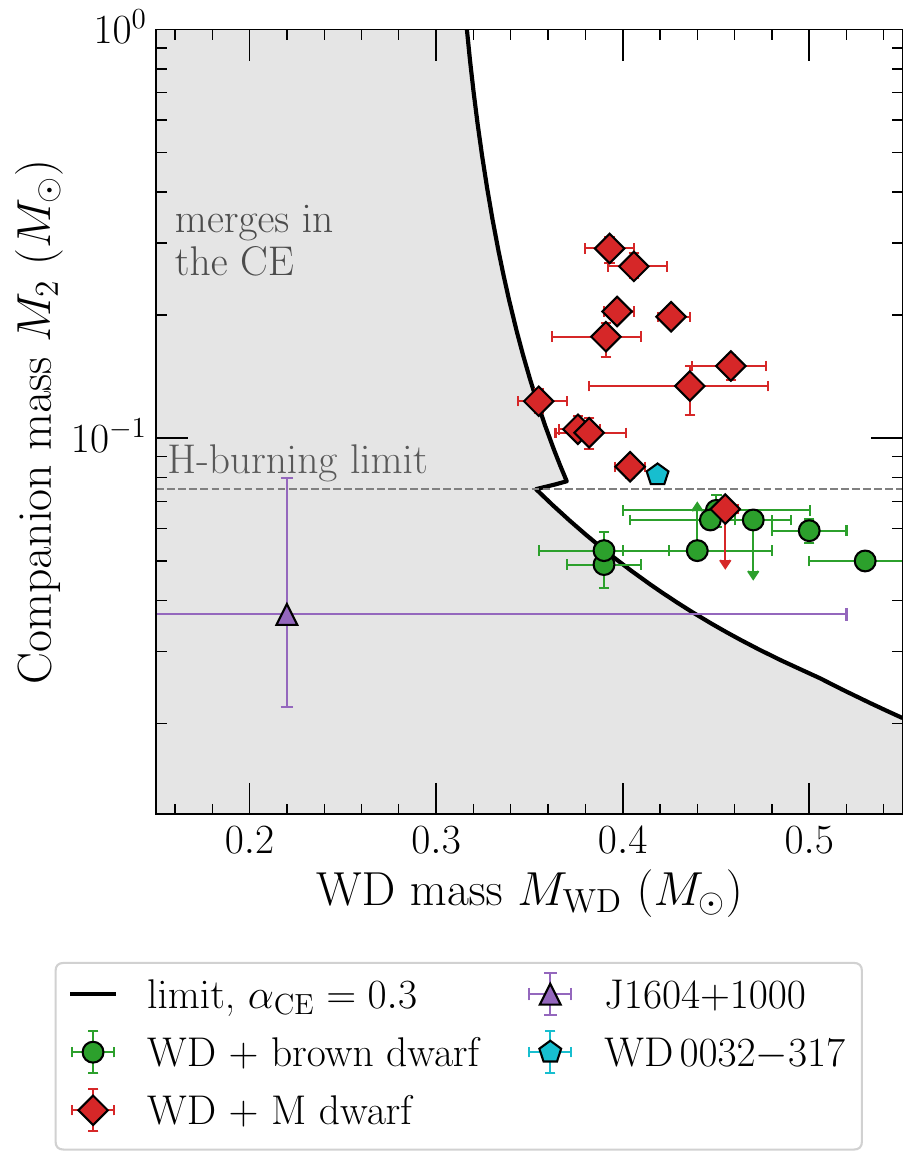}
\caption{The range of companion masses that survive the CE phase for different WD masses, for $M_1=0.8\msun$, $\alpha_{\rm CE}=0.3$ and $Z=0.02$ (solid line). The systems in the shaded region result in a merger during CE. However, evolution of binaries as CVs can move them into the shaded region, which is relevant for WDs more massive than $0.3\msun$. We also show the known low-mass WD + brown dwarf \citep{zorotovic_close_2022} and low-mass WD + M dwarf binaries \citep{brown_photometric_2023} and SDSS\,J1604+1000 \citep{irrgang_proto-helium_2021}, which apparently lies outside our limits (see text), with error bars spanning all of their solutions. For WD\,0032$-$317 we show the He core solution of \citet{hallakoun_irradiated-jupiter_2023}. \label{fig:thr}}
\vspace{5mm}
\end{figure}

Eq.~\ref{eq:alcrit} can be evaluated to obtain the lower limit on the companion mass of ELM WDs. A companion survives where $(\al)_{\rm crit}$ of Eq.~\ref{eq:alcrit} is below the adopted $\al$. We evaluate Eq.~\ref{eq:alcrit} on a grid of $\mwd$ and $M_2$, and the final result is shown in Fig.~\ref{fig:thr}, and summarized in Table~\ref{tab:thr}. An M dwarf can only survive in a binary with $\mwd\ge0.323\msun$ and a $0.05\msun$ brown dwarf needs $\mwd\ge0.398\msun$, for $M_1=0.8\msun$. Thus, we find that no ELM WD with mass less than $0.3\msun$ can harbor a dark companion that is either an M dwarf or a brown dwarf. 

The shown limit only applies to binaries just after the CE phase. In cataclysmic variables (CVs), with a period of a few hours, and in period bouncers, with period around an hour, the mass transfer from the non-degenerate companion can move the binaries into the shaded region in Fig.~\ref{fig:thr} \citep{hillman_unified_2020,schreiber_period_2023}. Hence, the limits for WDs more massive than $0.3 \msun$ should be treated with care.

\begin{table}[t!]
\centering
\caption{\justifying Minimum WD mass that keeps a companion of mass $M_2$ through a CE, for $\alpha_{\rm CE}=0.3$. For the M dwarfs, $M_2$ is the mass of each spectral type (SpT) in the online version of the table of \citet{pecaut_intrinsic_2013}.\label{tab:thr}}
\footnotesize
\setlength{\tabcolsep}{3pt}
\begin{tabular}{lccccc}
\hline\hline
$M_2$ & SpT & $R_2$ & \multicolumn{2}{c}{$M_{{\rm WD},\min}$ ($M_\odot$)} & $q_i$ \\
($M_\odot$) & & ($R_\odot$) & $M_1=0.8$ & $M_1=1.2$ & ($M_1=0.8$) \\
\hline
0.02 & BD & 0.092 & 0.557 & 0.665 & 40.0 \\
0.05 & BD & 0.081 & 0.398 & 0.441 & 16.0 \\
0.079 & M9\,V & 0.102 & 0.370 & 0.407 & 10.1 \\
0.162 & M5\,V & 0.180 & 0.346 & 0.379 & 4.9 \\
0.37 & M3\,V & 0.374 & 0.329 & 0.359 & 2.2 \\
0.50 & M1\,V & 0.496 & 0.324 & 0.354 & 1.6 \\
0.57 & M0\,V & 0.561 & 0.323 & 0.352 & 1.4 \\
 
\hline
\end{tabular}
\vspace{5mm}
\end{table}

\section{Discussion} \label{sec:discussion}
\subsection{Robustness to systematics} \label{sec:robust}
For $\alpha_{\rm CE}=1$, $M_1=0.8$--$1\msun$, and a $0.06\msun$ brown dwarf, \citet{zhang_formation_2026} obtained a minimum WD mass in the range of $0.28$--$0.39\msun$, for different model assumptions. For a similar binary, we obtain values in the range of $0.30$--$0.33\msun$, reproducing their result.

\begin{figure*}[t!]
\centering
\begin{minipage}[t]{0.4\textwidth}\centering\includegraphics[width=\linewidth]{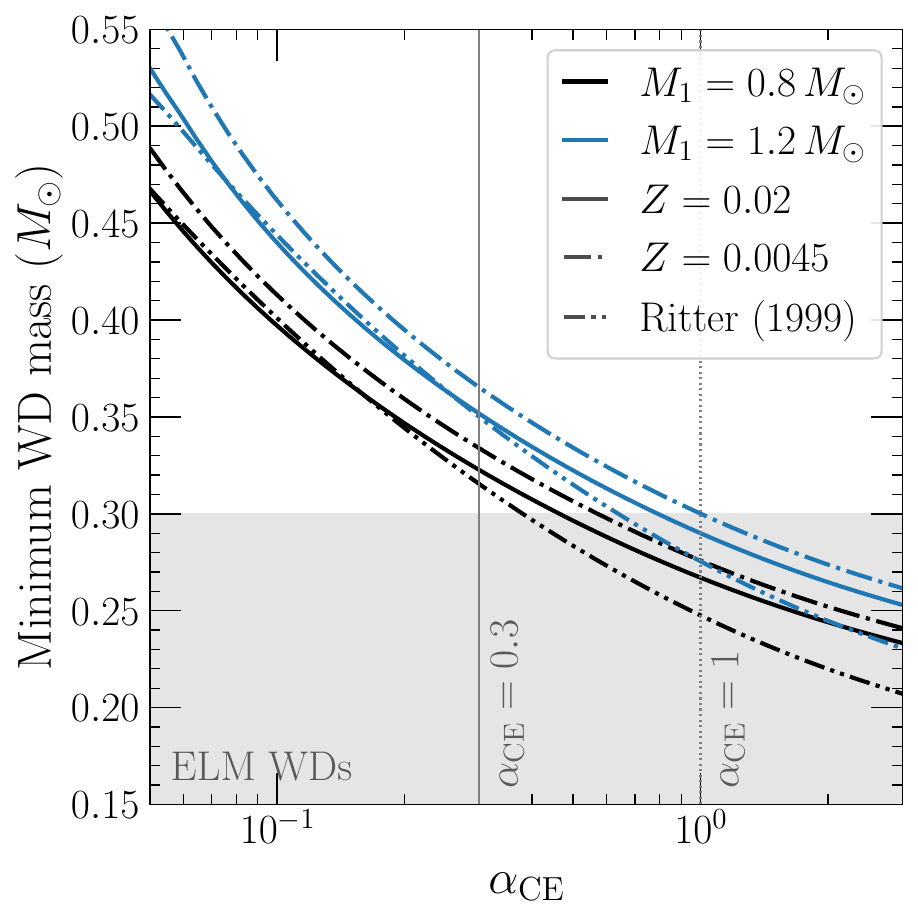}\\(a)\end{minipage}\\[3mm]
\begin{minipage}[t]{0.32\textwidth}\centering\includegraphics[width=\linewidth]{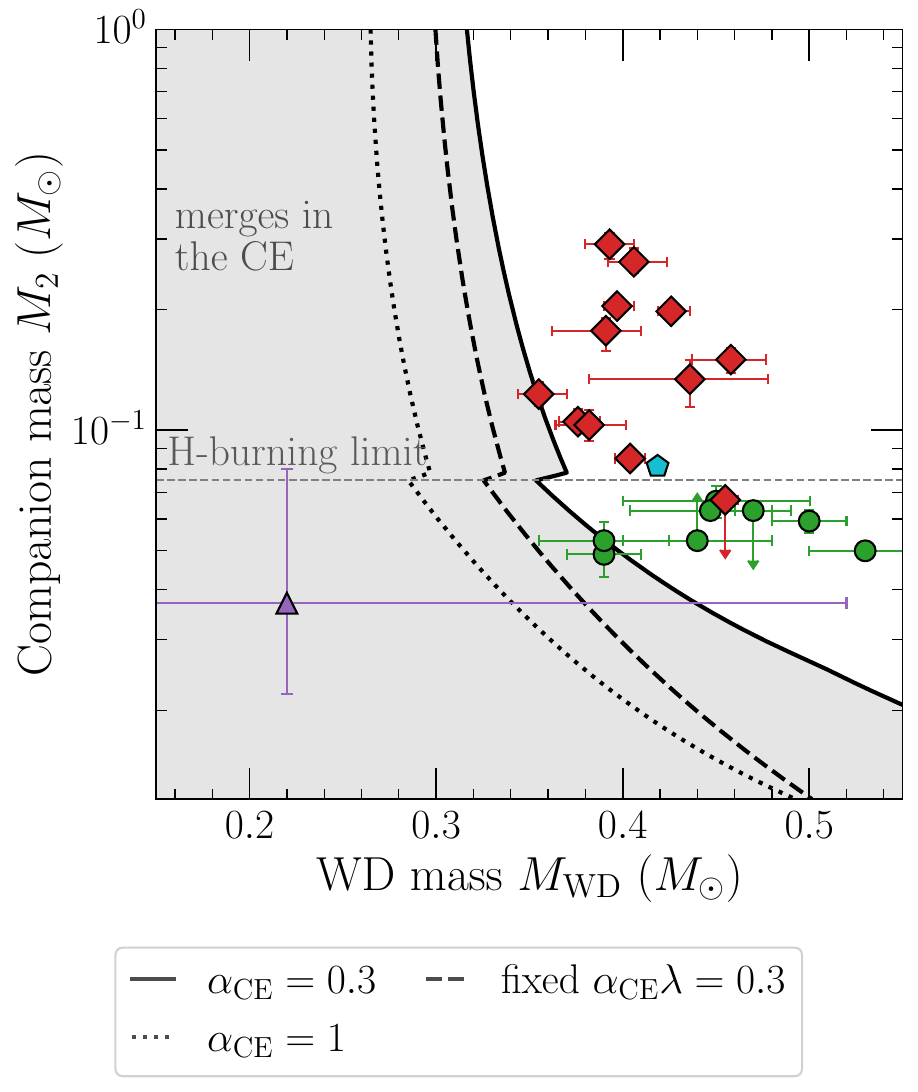}\\(b)\end{minipage}\hfill
\begin{minipage}[t]{0.32\textwidth}\centering\includegraphics[width=\linewidth]{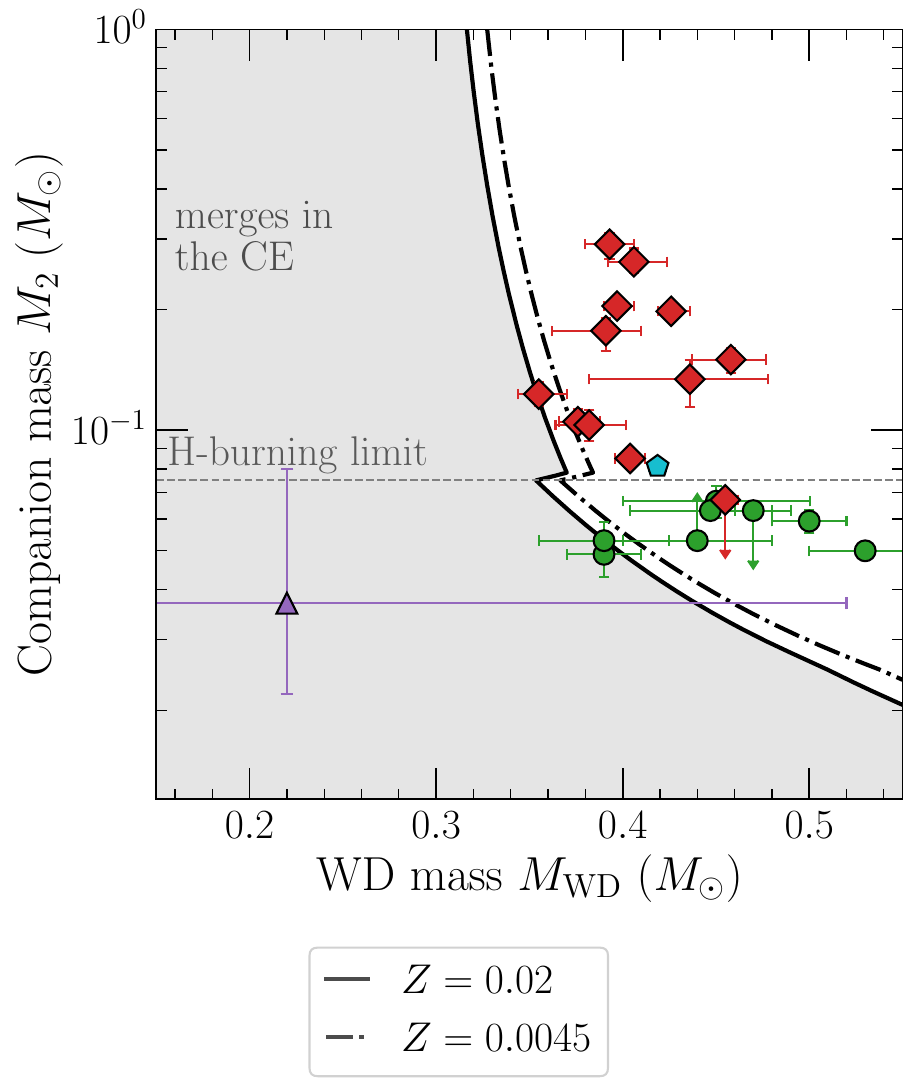}\\(c)\end{minipage}\hfill
\begin{minipage}[t]{0.32\textwidth}\centering\includegraphics[width=\linewidth]{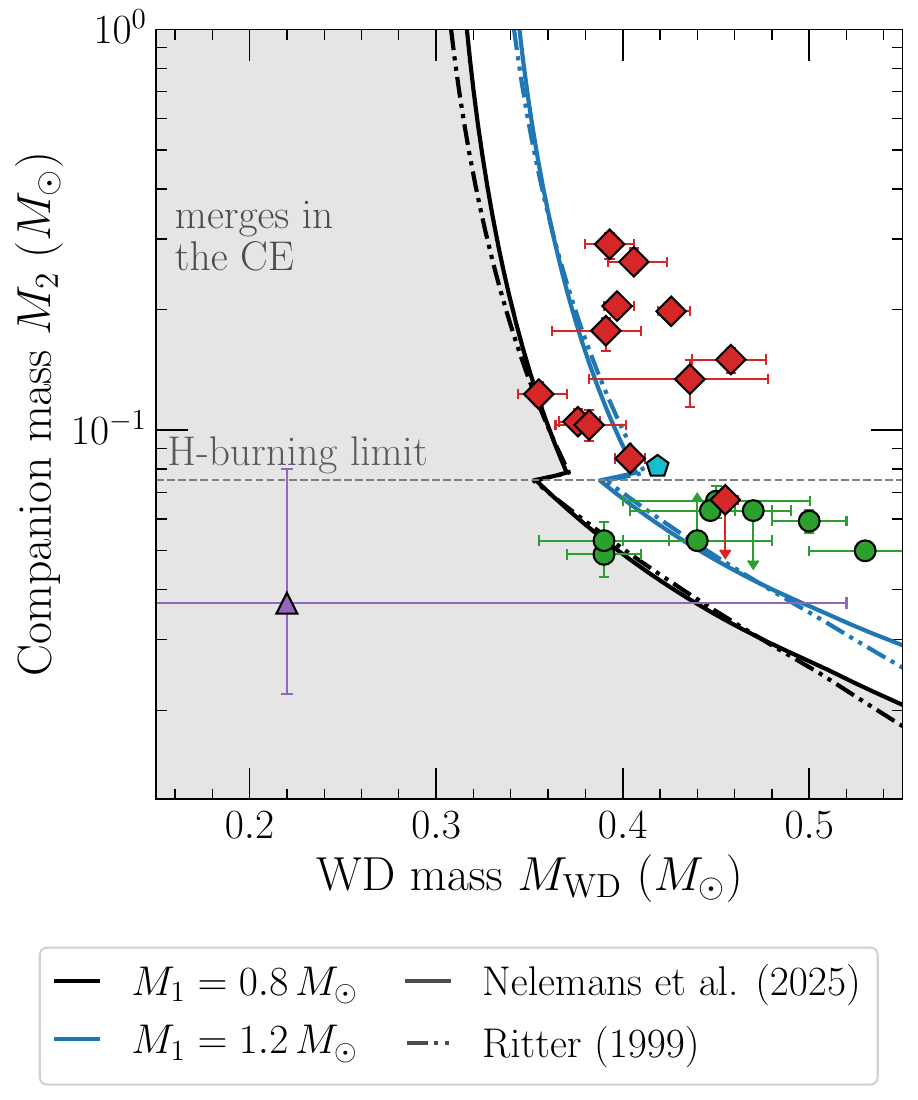}\\(d)\end{minipage}
\caption{(a) We plot the minimum WD mass that keeps an M dwarf companion, as a function of $\alpha_{\rm CE}$, for progenitors of 0.8 and $1.2\msun$, with the giant radius of Eq.~\ref{eq:rc} for $Z=0.02$ (solid) and $Z=0.0045$ (dash-dotted), and with the radius of \citet{ritter_analytical_1999} (dash-dot-dotted). The vertical lines mark $\alpha_{\rm CE}=0.3$ (solid) and 1 (dotted), and the shaded band marks ELM WDs. This shows the robustness of our result to variations in $\alpha_{\rm CE}$ -- even for much higher values, the dark companions of ELM WDs are likely to be compact objects.
(b)--(d) As Fig.~\ref{fig:thr}, the range of companion masses that survive the CE phase, (b) for $M_1=0.8\msun$ with $\alpha_{\rm CE}=0.3$ (solid) and 1 (dotted) and with a fixed $\al=0.3$ (dashed); (c) for $M_1=0.8\msun$ and $\alpha_{\rm CE}=0.3$, for $Z=0.02$ (solid) and $Z=0.0045$ (dash-dotted); (d) for $\alpha_{\rm CE}=0.3$ and $M_1=0.8\msun$ (black) and $1.2\msun$ (blue), with the giant radius of Eq.~\ref{eq:rc} (solid) and of \citet{ritter_analytical_1999} (dash-dot-dotted). The shaded region and the systems are as in Fig.~\ref{fig:thr}.\label{fig:rob}}
\vspace{5mm}
\end{figure*}

For a fixed progenitor mass $M_1$, we can get the minimum mass of the WD that can host an M dwarf companion for different $\alpha_{\rm CE}$, which is shown in Fig.~\ref{fig:rob}a. The limit on the minimum WD mass to host an M dwarf companion drops below $0.30\msun$ only for $\alpha_{\rm CE}\gtrsim0.46~(0.79)$ for $M_1=0.8\msun ~(1.2\msun)$, and even for $\alpha_{\rm CE}=1$ it remains $0.27\msun$ ($0.29\msun$). 

For higher initial masses, our conclusions become even more robust. For $M_1\gtrsim2\msun$ the He core is not degenerate and Eq.~\ref{eq:rc} no longer applies, but the envelope is more massive with higher binding energy. So a low-mass companion is even less likely to survive, and our conclusions hold. In Fig.~\ref{fig:rob}b, we also show our result for different CE physics assumptions, including for fixed $\al=0.3$, which robustly shows that dark companions cannot be either M dwarfs or brown dwarfs.

Metallicity enters our calculation through the giant radius (Eq.~\ref{eq:rc}), $R_{\rm ZAMS}$, and $L_1$. For the intermediate metallicity $Z=0.0045$, the minimum WD mass that keeps an M dwarf rises to $0.334\msun$ ($0.365\msun$) for $M_1=0.8\msun$ ($1.2\msun$) (dash-dotted lines in Figs.~\ref{fig:rob}a and \ref{fig:rob}c). At $Z=0.0045$ the limit drops below $0.30\msun$ only for $\alpha_{\rm CE}\gtrsim0.57~(1.0)$, so a lower metallicity makes our conclusions more robust.

The core mass--radius relation of giants is also model dependent, particularly at lower core masses \citep{chen_formation_2017}. The power-law fit of \citet{ritter_analytical_1999} to the relation of \citet{rappaport_relation_1995}, $R_1=10^{3.58}\mwd^{4.21}$ for $Z=0.02$, gives larger radii than Eq.~\ref{eq:rc} below $\mwd\approx0.37\msun$. With this radius, the minimum WD mass that keeps an M dwarf for $M_1=0.8\msun$ ($1.2\msun$) is $0.315\msun$ ($0.350\msun$) for $\alpha_{\rm CE}=0.3$, and $0.25\msun$ ($0.28\msun$) for $\alpha_{\rm CE}=1$ (dash-dot-dotted lines in Figs.~\ref{fig:rob}a and \ref{fig:rob}d). Thus, our results remain robust to changes in the core mass--radius relation of giants.

\subsection{Comparison with known systems} \label{sec:obs}
In Fig.~\ref{fig:thr}, we compare our limits with known low-mass WD + M dwarf \citep{brown_photometric_2023} and low-mass WD + brown dwarf \citep{zorotovic_close_2022,hallakoun_irradiated-jupiter_2023} binaries. Every system is consistent with our limits, within uncertainties, and we find no WD below $0.35\msun$ with a main-sequence companion, as we predict.

The only system in Fig.~\ref{fig:thr} that appears to disagree, SDSS\,J1604+1000 \citep{irrgang_proto-helium_2021}, has large measurement uncertainties and we find that its formation as an ELM WD cannot be explained without invoking unphysically large values of $\al$. Hence, it is likely that the high-mass solutions are the true system parameters, placing it near 0.4$\msun$ for the WD and near the hydrogen burning limit for the brown dwarf.

Another interesting and relevant system is HS\,2231+2441, an HW Vir type binary showing both eclipses and a reflection effect, with an orbital period of 2.65\,h \citep{ostensen_hs_2008}. \citet{almeida_hs_2017} reported the primary as a low-mass WD with a mass of $0.19\msun$ or $0.288\msun$, in a binary with a brown dwarf companion with a mass of $0.036\msun$ or $0.046\msun$, respectively. This system would lie in the forbidden region of our result. However, recent works, which combine spectroscopy with the \textit{Gaia} parallax, classify the primary as a hot subdwarf B (sdB) star, with masses of $0.31^{+0.05}_{-0.04}\msun$ \citep{schaffenroth_hot_2022}, $0.48\pm0.05\msun$ \citep{zhao_characterizing_2026}, or $0.44^{+0.08}_{-0.07}\msun$ \citep{latour_arizona-montrespectroscopic_2026}. The most recent solutions place the system in the allowed region of Fig.~\ref{fig:thr}. An sdB star in a binary forms when its progenitor loses its envelope near the tip of the red giant branch \citep{heber_hot_2016}, when the giant is much more evolved than the progenitors of ELM WDs. In such a system, the CE starts from a much wider orbit and can release enough orbital energy to unbind the envelope without destroying the companion. Thus, our work provides an easy check to verify the validity of measured binary parameters and any solution that places a system in the forbidden region should be treated with caution.

\citet{brown_elm_2016} discovered an ELM WD, J1555+2444, with an M dwarf companion. However, follow-up spectroscopy of the WD showed no detectable orbital motion. This system lies in our forbidden region and cannot be a compact ELM WD + M dwarf binary. Thus, as also noted by \citet{brown_elm_2016}, this is either a triple system or a chance superposition.

We searched the CV WD masses measured and compiled by \citet{pala_constraining_2022} and find no CV with a WD mass lower than $0.35 \msun$. The lowest-mass WD is in HY Eri with a WD mass of $ 0.42 \msun$ and companion mass of $0.24 \msun$, and is in our allowed region \citep{beuermann_neglected_2020}. Our calculation can also be used to place lower limits on the WD mass in systems where only the donor mass is measured. In particular, the polar CSS1603+19 has a donor brown dwarf with a mass of $0.065 \msun$ but no measured WD mass \citep{liu_css160319_2023}. We can now improve the lower limit placed by \citet{liu_css160319_2023} and place a lower limit of $> 0.3\msun$ for the WD.


\subsection{Implications for photometric surveys} \label{sec:implications}

Our results show that the dark companion of a He core WD below $\approx0.3\msun$ can only be a WD or a neutron star, both interesting in their own right. The formation of neutron stars requires massive progenitors ($\gtrsim8\msun$) and typically involves natal kicks, which often disrupt the binary. Thus, in the majority of observed systems, the dark companion of an ELM WD is likely to be a more massive WD.

We can also use our results to directly identify the most interesting systems for follow-up. Many ELM WDs show sinusoidal lightcurve variations in photometric surveys such as ZTF \citep{burdge_systematic_2020}, and will do so in LSST. Typically, in WD binaries, such variations can be due to pulsations, reflection, spots, Doppler beaming, or ellipsoidal variations.  The reflection effect is negligible for compact companions and is not expected in the absence of M dwarf or brown dwarf companions. Pulsating WDs are restricted to the WD instability strip in effective temperature and surface gravity, and have periods less than a couple of hours \citep{corsico_pulsating_2019}. Further, to the best of our knowledge, no magnetic field has been measured in any ELM WD, despite more than a hundred ELM WDs having medium-resolution spectra \citep{brown_elm_2020,kosakowski_elm_2023}. In the absence of a magnetic field, the surface of WDs would homogenize. Spots can produce detectable lightcurve variations even in weakly magnetic WDs \citep{kilic_dark_2015} but only follow-up observations can rule them out in individual systems. Thus, once aliasing and other data-quality issues are ruled out, a sinusoidally varying lightcurve that is observed in ELM WDs is likely to be ellipsoidal variation or Doppler beaming. 

Doppler beaming is expected only in binaries with large mass ratio and orbital periods of a few hours \citep{shporer_ground-based_2010,adamane_pallathadka_presaging_2026}. In ellipsoidal variation, the massive companion tidally distorts the inflated primary, leading to variation in emitted light, and has even been observed at orbital periods beyond 10 hours \citep{adamane_pallathadka_discovery_2024}. Thus, we can not only identify double WD binaries, but by modeling the lightcurve we can measure the allowed mass range for the companion. Once identified, only a few spectroscopic exposures are sufficient to measure the radial velocity semi-amplitude and then fully solve for the secondary mass \citep{burdge_systematic_2020,el-badry_birth_2021}. In the era of LSST, where we expect to obtain lightcurves for a large number of \textit{Gaia}-detected ELM WDs, this technique can be used to estimate the companion mass range, without any spectroscopy.

A secure detection of an M dwarf or brown dwarf companion to a WD in the region forbidden by Fig.~\ref{fig:thr} would be extremely interesting. It would require either anomalously high values of $\alpha_{\rm CE}$, or energy sources other than the orbital energy that help unbind the envelope, such as recombination or accretion energy \citep{ivanova_common_2013,claeys_theoretical_2014}. In particular, we assumed a complete destruction and merger of the companion when it overflows its Roche lobe. This assumption seems justified considering that stable mass transfer from the non-compact companion, as in CVs, is not realistic due to the already existing CE and the shrinking orbit caused by the additional drag. However, it is unclear whether a small amount of accretion of the companion's mass by the He core of the giant or some infall of the CE material onto the He core would release enough energy to eject the envelope and form a detached binary of an ELM WD with a non-compact companion. Similarly, jets launched by the accreting companion, possibly driven by strong magnetic fields, could in principle expel the envelope and leave the binary intact \citep{lopez-camara_jets_2022,soker_jets_2025}. While no such system has been observed so far, and all the well-characterized systems agree with our results, our limits make such systems straightforward to search for. The detection of any ELM WD in a binary with a brown dwarf or M dwarf in the forbidden region would immediately indicate anomalous binary interaction physics.

\section*{Acknowledgments}
G.A.P. acknowledges helpful discussions with Nadia L. Zakamska. 

Claude, a large language model tool by Anthropic, was used for this work. It was used to write the code and to edit the manuscript, but with a human involved in directing it and verifying the code. Every piece of code written in producing this work was checked by a human and is released in a public GitHub repository\footnote{\url{https://github.com/ap-gautham/ELMCompanions_MustBe_WDNS}}, for transparency. All the ideas are human-generated, all the numbers are checked by a human, all the text is written by a human, and all the citations were placed by a human.

\bibliographystyle{aasjournal}
\bibliography{references}

\end{document}